\documentclass{JFM-FLM_Au}

\usepackage{graphicx}
\usepackage{dcolumn}
\usepackage{bm}
\usepackage{color}
\usepackage{url}
\usepackage{soul}
\usepackage{mathtools}
\usepackage{amsmath}
\usepackage{amssymb}

\lefttitle{C.K. McCarthy and S.J. Benavides}
\righttitle{Journal of Fluid Mechanics}

\title{Vortex-free two-dimensional turbulence and the recovery of self-similarity}

\author{Colm K. McCarthy \and Santiago J. Benavides}

\affiliation{School of Mathematics and Maxwell Institute for Mathematical Sciences, University of Edinburgh, Edinburgh, UK}

\corresau{Santiago J. Benavides, \email{Santiago.Benavides@ed.ac.uk}}

\begin{document}
\maketitle

\begin{abstract}
The standard theory for two-dimensional (2D) turbulent flows posits the existence of a self-similar `inertial' range of scales whose one-dimensional energy spectrum $ E(k) $ scales with wavenumber $ k $ according to $ k^{-5/3} $.
Although this theory is generally accepted, recent studies argue that, with sufficient resolution, strongly coherent and energetic vortices form in the inertial range which violate the theory's assumptions and cause a breakdown of its predictions. However, these findings have garnered little attention due to non-standard large-scale dissipation or non-stationarity, as well as difficulties isolating the proposed mechanism.
In this work, we confirm this breakdown for forced-dissipative 2D turbulence with linear friction, and attribute it, in agreement with previous work, to the formation of coherent vortices.
Whereas past arguments were based on filtering vorticity snapshots, we provide the first dynamical evidence that vortices cause the breakdown by suppressing their formation using fractal Fourier decimation, a numerical technique that removes random Fourier modes to produce effective spatial dimensions below two.
The resulting vortex-free 2D turbulence exhibits a $ k^{-5/3} $ spectrum and constant inverse energy flux, restoring `classical' scaling behaviour even when using localised large-scale dissipation previously thought to produce a bottleneck effect.
Surprisingly, shell-to-shell energy transfers are nearly identical in the standard and vortex-free simulations, suggesting that, unlike in 2D condensates, the breakdown is not caused by vortex-induced non-local transfers.
Finally, we present evidence that vortex formation is suppressed below a critical dimension $ 1.9995 < D_c \leq 2 $, hinting at a phase transition at or near $ D_c = 2 $.
\end{abstract}



\section{Introduction}
\label{sec:Intro}
In three-dimensional (3D) homogeneous and isotropic turbulence, kinetic energy injected at large scales is transferred to smaller scales via vortex stretching and strain self-amplification until it reaches the viscous dissipation scale where it is removed from the system \citep{lesieur2008,Johnson2020}. Many real-world systems are constrained to two-dimensional (2D) motion by distinct physical mechanisms: large aspect ratios in soap films, rotation and stratification in planetary atmospheres, or strong magnetic fields in conducting fluids \citep{vallis2017, davidson2013,alexakis2018}. Unlike 3D flows where energy is the only quadratic conserved quantity, the geometry of 2D turbulence results in the conservation of both energy and enstrophy (mean-squared vorticity). This extra conserved quantity restricts energy from being transferred to smaller scales, and is instead transferred to large scales via so-called vortex thinning until it reaches the domain size or is dissipated by a large-scale dissipation mechanism \citep{boffetta2012,alexakis2018,Eyink2006,Chen2006,xiao2009}. On the other hand, enstrophy is transferred to smaller scales.

How energy flows between the forcing and dissipation scales is central to understanding the self-organisation of flow structures. The most celebrated theory of turbulence suggests the presence of a constant flux (`cascade') of energy through these scales, composed of \textit{local} energy transfers between structures of a similar size \citep{Frisch_1995,lesieur2008,Eyink2009,Cardesa2017,alexakis2018}. This results in a \textit{self-similar} `inertial' range of scales, whose properties are only determined by their scale and the energy flux through such scales. From these assumptions, and using essentially only dimensional arguments, one arrives at estimates for typical velocity and time scales in the energy cascade inertial range: powerful estimates used in many scientific fields to this day \citep{Grabowski2013,Waterhouse2014,Pearson2017,Moser2021}. A corollary to this, and indeed how these assumptions are typically verified, is the existence of a one-dimensional energy spectrum $E(k)$ which scales with wavenumber $k$ according to $k^{-5/3}$. A similar picture is painted for the inertial range associated with the enstrophy cascade, which results in the prediction of $E(k) \propto k^{-3}$.

For 3D turbulent flows, this idealised scenario was known to fail from early on. Spatially and temporally intermittent dissipation rates, concentrated within intense coherent vorticity structures, cause a breakdown of self-similarity in the inertial range in what is referred to as intermittency \citep{Dubrulle2019,Buaria2026}. There is also the well-documented `bottleneck' effect near the dissipation scale which causes deviations from the predicted scaling in the energy spectrum \citep{Donzis2010,Buaria2020,Kamal2024}. That said, the breakdown of self-similarity is most noticeable at scales close to the dissipation length and for higher moments of velocity increments. Therefore, the energy spectrum deviates only slightly from the predicted $k^{-5/3}$, and the powerful dimensional arguments giving estimates of typical velocity and time scales remain valid. Indeed, many studies have argued that the forward energy cascade is local, supporting at least one of the major assumptions in the theory \citep[e.g.,][]{Eyink2009,Aluie2009,Cardesa2017}. 

For 2D turbulence, the general consensus seems to be that the situation is better than that of its 3D counterpart, with most studies reporting $k^{-5/3}$ scaling in the inverse cascade inertial range in both numerical simulations \citep{MaltrudVallis1991,Boffetta2000,boffetta2007,xiao2009,boffetta2010,boffetta2012,mizuta2013} and experiments \citep{Sommeria1986,Paret1998,rutgers1998,bruneau2005,Xia2017,Xia2019}. 
This is associated with local energy transfers along the self-similar inertial range, as described by Kraichnan-Leith-Batchelor (KLB) similarity theory \citep{kraichnan1967,Leith1968,batchelor1969}. Similarly, various measures of intermittency have shown that it is either very weak or entirely absent \citep{Paret1998,Boffetta2000,Muller2025}.

Despite the apparent consensus, a handful of authors have challenged these conclusions. Starting from the work of \cite{borue1994}, many studies of forced 2D turbulence have shown clear deviations from the $k^{-5/3}$ prediction in the inverse energy cascade inertial range \citep{borue1994,SmithYakhot1994,danilov2001long,danilov2001,scott2007,Vallgren2011,Fontane2013,mizuta2013,Burgess2015,valadao2026}. 
These studies all support the following conclusion: with sufficient separation between the forcing and dissipation scales, a steepening of the energy spectrum beyond the $k^{-5/3}$ prediction is observed. Indeed, one can verify that all previous studies showing a $-5/3$ exponent violate this criterion, whether by forcing in the small-scale dissipation range to maximise the size of the inverse cascade inertial range \citep{MaltrudVallis1991,xiao2009,mizuta2013} or by forcing near the large-scale dissipation range, an effect that is particularly relevant when linear friction acts on the flow \citep{Sommeria1986,Paret1998,rutgers1998,Boffetta2000,bruneau2005,boffetta2010,Xia2017,Xia2019}. 
Due to numerical limitations restricting resolution, the earlier studies showing a steepening of the energy spectrum used either a localised large-scale dissipation (so-called `hypo-friction') or a strong linear friction. The former has been argued to produce a bottleneck at large scales \citep{Bos2009}, whereas the latter (at the resolutions available at the time) could neither produce a constant flux inertial range nor show significant deviation from the $k^{-5/3}$ power law. These facts put the relevance and robustness of this steepening into question. More recently, though, the steepening has been clearly shown in transient studies with no large-scale dissipation \citep{scott2007,Fontane2013,Burgess2015,valadao2026} as well as steady-state simulations at much larger resolutions with weaker linear friction \citep{Vallgren2011,mizuta2013}. To date, a forced-dissipative, steady-state turbulent simulation with a $k^{-5/3}$ energy spectrum, constant inverse energy flux, and a well-resolved enstrophy cascade range has not been achieved.

The underlying physical mechanism responsible for this spectral steepening is believed to be the presence of strongly coherent and energetic vortices which form within the energy cascade inertial range once the forcing scale is sufficiently far from any dissipation scale \citep{borue1994,SmithYakhot1994,danilov2001long,danilov2001,scott2007,Vallgren2011,mizuta2013,Fontane2013,Burgess2015,valadao2026}. 
Beyond a steepening of the predicted energy spectrum, the KLB prediction for passive scalar diffusion in 2D turbulence does not hold in the presence of such inertial range vortices \citep{Meunier2025}.
These are not condensate vortices at the largest scales of the domain, but rather a multi-scale `gas' of vortices similar to what has been observed since the work of \cite{mcwilliams1984} in decaying turbulence \citep{mcwilliams1984,benzi1987,Benzi1988,Carnevale1991,Burgess2017,BurgessScott2017,BurgessScott2018}. 
To study the footprint of the vortices on flow statistics, past work separated the vortices from the `incoherent' background flow using filtering techniques: typically a thresholding of the vorticity following \cite{borue1994}, although other measures and approaches have also been investigated \citep{Farge1999,Schneider2006,valadao2026}. One then tends to find that the background flow recovers the KLB prediction with an energy spectrum of the form $k^{-5/3}$, suggesting that vortices are responsible for the steepening of the spectrum. This is reminiscent of the study of condensates \citep{Chertkov2007,Xia2008,Xia2011Nature}.

While certainly pointing to a plausible mechanism, this approach is not without its drawbacks. First of all, the filtering requires choosing a criterion for what defines a `vortex' (e.g. vorticity or swirling strength) and some threshold for said quantity of interest. Both of these choices inevitably affect the quantitative results. In a simulation with a truly multi-scale gas of vortices, one threshold value is not enough to capture vortices at all scales. Choosing a large threshold will not capture coherent vortices with smaller vorticity, whereas a small threshold might classify `incoherent' regions as coherent vortices. This effect is potentially responsible for the observations of background flows with a steepened spectrum \citep{Vallgren2011,valadao2026}, which challenges the robustness of this mechanism for steepening, and might also explain the large discrepancy between reported vortex-background energy partition, with reported vortex energy fractions of 4\% \citep{valadao2026}, more than 50\% \citep{Vallgren2011}, and 90\% \citep{Fontane2013}.
Second, the filtering of snapshots is a diagnostic applied to a system which already contains vortices and steepening, providing little evidence that vortices are causally responsible for the steepening itself. Furthermore, the \textit{dynamics} of the decomposed fields are not typically considered, and indeed are not straightforward to derive without further simplifying assumptions \citep{valadao2026}. This is because the thresholding operator does not satisfy the properties necessary for Reynolds decomposition. Side-effects include the possibility of conflating filter properties such as mask area (which, incidentally, might depend on time and should therefore also be accounted for in the dynamics) with dynamical properties of the fields themselves. 

How the presence of these vortices causes the breakdown of KLB theory is less clear. 
Long-lived, isolated coherent structures violate the homogeneity assumed for a self-similar energy cascade inertial range. Indeed, in 3D turbulence, it is coherent structures in the form of vortex filaments which violate homogeneity and result in intermittency \citep{ShePRL1991,ShePRSA1991,Farge2001,Dubrulle2019,Buaria2026,Mukherjee2026,kankaria2026}. 
Despite this, intermittency corrections in 3D do not lead to significantly different predictions for the energy spectrum, making the role of the violation of homogeneity in the steepening of the spectrum in 2D turbulence uncertain.
Another assumption that is potentially violated is that of local energy transfers along the inverse cascade inertial range. However, even in the absence of inertial range vortices, this is a somewhat contested topic. In this case, non-local energy transfers are well documented in the inverse energy cascade range of 2D turbulence \citep{MaltrudValli1993}, yet it is also argued from both theoretical and numerical grounds that the inverse cascade is instead only weakly local \citep{Kraichnan1971,Eyink2006,Chen2006,xiao2009,Aluie2009}. What is expected for vortex-dominated flows is in any case more extreme non-locality, with direct energy transfers between the vortex scale and, for example, the forcing scale. This occurs in 2D turbulence in the presence of strong domain-scale vortex condensates, where there is a clear measurement of non-local energy transfers between the condensate and smaller scales \citep{Rubio2014,Linkmann2020,Guzman2020,deWit2022,Ding2026}.
Attempts to measure these non-local transfers in vortex-dominated inertial ranges have not produced conclusive evidence \citep{danilov2001long,Vallgren2011}, showing transfer functions that look effectively indistinguishable from those of runs without strongly coherent vortices. 

In this study, we revisit the breakdown of `classical' KLB predictions in forced 2D turbulence at steady-state. We give further proof of the robustness of spectral steepening with a new series of simulations (Section \ref{sec:drag_nn2}) and present the first dynamical evidence that vortices are the cause of this steepening (Section \ref{sec:fractal}). The latter is achieved by suppressing vortex formation using a method called fractal Fourier decimation \citep{frisch2012}. Fractal Fourier decimation is a Fourier-space filtering technique that reduces the effective spatial dimension $D$ of the flow by retaining each Fourier mode independently at random with probability $h_k\propto k^{(D-2)}$, so that the number of surviving modes within a ball of radius $k$ scales as $k^D$. 
We present evidence that strongly coherent and energetic vortices disappear entirely below some critical fractal dimension $1.9995<D_c<2$.
Vortex-free dynamics are shown to behave according to KLB theory: even in the presence of localised hypo-friction, an inverse energy cascade inertial range with constant energy flux and a $k^{-5/3}$ energy spectrum is found. 
By comparing regular and vortex-free 2D turbulence simulations, we find that energy transfers in both cases look nearly identical, leaving the question of what exactly causes the breakdown unanswered. 

\section{Spectral steepening of 2D turbulence in the presence of linear friction \label{sec:drag_nn2}}
\subsection{Background, numerical implementation, and observables}
We consider an incompressible, 2D fluid on a square periodic domain with side-lengths $L = 2\pi$, forced at intermediate scales and subject to both small-scale viscous dissipation and large-scale friction. The incompressibility constraint permits the definition of a scalar streamfunction $\psi(\mathbf{x}, t)$ such that $\bm{u} = (u_x,u_y)=(\partial_y \psi, -\partial_x \psi)$. The dynamics are written in terms of the scalar vorticity, the 2D curl of the velocity, $\omega = \partial_x u_y - \partial_y u_x = -\nabla^2 \psi$:
\begin{equation}
\partial_t \omega + \bm{u} \cdot \nabla \omega = (-1)^{n+1}\nu_n \nabla^{2n} \omega - \mu \omega + f,
\label{eq:vorticity}
\end{equation}
where $f$ is the forcing, $-\mu \omega$ is the friction which acts as a large-scale sink, and $(-1)^{n+1}\nu_n \nabla ^{2n} \omega$ is a hyperviscosity, replacing standard Newtonian viscosity ($n=1$). The hyperviscosity provides sharp dissipation at small scales, allowing for smaller-scale forcing that remains unaffected by the small-scale dissipation. When $\mu = \nu_n=|f|=0$, Eq. \eqref{eq:vorticity} conserves (kinetic) energy $E = (1/2) \int \psi \, \omega \ d^2 x$ and enstrophy $\Omega= (1/2)\int \omega^2 \ d^2 x$. 

We employ band-limited random, white-in-time forcing as described in \cite{chan2012}. At every time step, the Fourier transform of the forcing, $\hat{f}(\bm{k},t)$, is set to zero, except for a randomly chosen mode within the wavenumber range $k_f -\Delta k\leq k \leq k_f +\Delta k $, with $k_f$ being the forcing wavenumber. This mode is given a random complex phase and an amplitude $ k_f\sqrt{2 \epsilon_{\text{in}}/\Delta t}$, where $\Delta t$ is the time step. This forcing is chosen as it injects energy at a rate $\int \psi \, f \ d^2x = \epsilon_{\text{in}}$ on average, where $\epsilon_{\text{in}}$ is an input parameter in our simulations. Random forcing has been suggested to promote vortex formation \citep{mizuta2013}, implying that a deterministic forcing function would be a more challenging test for vortex formation in the inertial range. However, the deterministic forcing runs performed by \cite{mizuta2013}, which show a clear $-5/3$ spectrum, force near the hyperviscous dissipation range, violating the conditions proposed by the many studies showing robust steepening. Indeed, we have performed tests with their deterministic forcing for a well-resolved forcing scale and found once again the formation of strongly coherent and energetic vortices. We therefore retain random forcing, given its simplicity and consistent energy injection rate between runs.

All physical quantities are non-dimensionalised using the domain size $L = 2\pi$ (which sets the fundamental domain wavenumber $k_0 = 1$) and the energy injection rate $\epsilon_{\text{in}}$ as characteristic physical scales. The non-dimensionalised system is specified by four primary input control parameters: the forcing wavenumber $k_f$, the energy injection rate $\epsilon_{\text{in}}$, the hyperviscosity coefficient $\nu_n$, and the linear friction coefficient $\mu$. These input parameters determine the two primary dimensionless control numbers governing the system dynamics, the small-scale Reynolds number $Re$ and the large-scale Reynolds number $Re_\mu$, defined respectively as
\begin{equation}
Re = \frac{\epsilon_{\text{in}}^{1/3}}{k_f^{\frac{6n-2}{3}}\nu_n}, \qquad Re_{\mu} = \frac{\epsilon_{\text{in}}^{1/3}k_f^{2/3}}{\mu}.
\label{eq:reynolds_numbers}
\end{equation}
Other relevant scales include $k_\nu \sim (k^2_f \epsilon_{\text{in}} \nu_n^{-3})^{1/(6n)}$, the small-scale hyperviscous dissipation scale, and $k_\mu \sim (\epsilon_{\text{in}} \mu^{-3})^{-1/2}$, the large-scale friction dissipation scale. Note that $Re = (k_\nu/k_f)^{2n}$ and $Re_\mu = (k_f / k_\mu)^{2/3}$, so that an increase in $Re$ or $Re_\mu$ corresponds to a larger respective inertial range.

The primary objective of our numerical simulations in this section is to investigate the statistical properties of the inverse energy cascade over an expanding inertial range: increasing the separation between the forcing scale and large-scale friction dissipation scale,  while also maintaining a sufficient separation between forcing and small-scale dissipation scales. To achieve this, we performed runs with increasing large-scale Reynolds number $Re_\mu$ while holding the small-scale Reynolds number fixed. In practice, since the domain size is fixed at $L=2\pi$, this amounted to increasing $k_f,\epsilon_{\text{in}}$ and $\mu$ for subsequent runs. The friction coefficient $\mu$ was adjusted in such a way so as to maintain the large-scale dissipation scale fixed between runs (typically $k_\mu \sim 5$). The value of $\epsilon_{\text{in}}$ scaled in the same way as $k_f$, so that the typical velocity at the forcing scale, $u_f=u(k_f) \sim (\epsilon_{\text{in}}/k_f)^{1/3}$, stayed fixed between runs. To keep $Re$ fixed with increasing $k_f$, the hyperviscosity $\nu_n$ was lowered, with a corresponding increase in the resolution of the simulation $N$ (with $N^2$ total grid points representing the flow) in order to keep the run well-resolved. For each doubling of $k_f$, $N$ was also doubled. 
Throughout this section, we employ only weak hyperviscosity, choosing $n=2$. A stronger hyperviscosity, with $n=8$, is explored in Appendix \ref{app:nn8_results}, allowing for an even larger inertial range. 
Parameter values for the runs performed in this study can be found in Table \ref{tab:simulation_params}. 
\begin{table}
    \begin{center}
    \begin{tabular}{l | c c c c c c c c c c}
        \toprule
        \midrule
        & $N$ & $N_{\text{ens}}$ &$\epsilon_{\text{in}}$ & $k_f$ & $\Delta k$ & $\nu_n$ & $\mu$ & $Re_{\mu}$ & $Re$ & Precision \\
        \hline
            Section \ref{sec:drag_nn2}                      & $512$ & 4 & $1.76$ & $24$ & 1/2 & $2.50 \times 10^{-7}$ & 0.1000 & 100 & 121 & Single\\
            $n = 2$     &$1024$ & 4 & $3.52$ & $48$ & 1 & $3.12 \times 10^{-8}$ & $0.1260$ & 159& 121 & Single \\
               & $2048$ & 4 & $7.04$ & $96$ & 2 & $3.91 \times 10^{-9}$ & 0.1587 & 253 & 121 & Single\\
               & $4096$ & 2 & $14.08$ & $192$& 4 & $4.88 \times 10^{-10}$ & 0.2000 & 402 & 121 & Single\\
               & $8192$ & 1 & $28.16$ & $384$& 8 & $6.10 \times 10^{-11}$ & 0.2520 & 638 & 121 & Single\\
               \midrule
        \hline
               Section \ref{sec:fractal}& $2048$ & 10 & $7.04$ & $96$ & 2 & $3.91 \times 10^{-9}$ & 0.1587 & 253 & 121 & Single\\
                $n=2$             & $4096$ & 10 & $14.08$ & $192$& 4 & $4.88 \times 10^{-10}$  & 0.2000 & 402 & 121 & Single\\
              $1.98\leq D<2$ & $8192$ & 4--10 & $28.16$ & $384$& 8 & $ 6.10 \times 10^{-11}$ & 0.2520 & 638 & 121 & Single\\
        \hline
         Appendix \ref{app:nn8_results}& $512$ & 4 & $5$ & $72$ & 1/2 & $2.44 \times 10^{-33}$ & 0.1250 & 237 & 23250 & Single \\
            $n = 8$    &$1024$ & 4 & $10$ & $144$ & 1 & $7.45 \times 10^{-38}$ & 0.1575 & 376 & 23250  & Double \\
               & $2048$ & 4 & $20$ & $288$& 2 &$2.27 \times 10^{-42}$ & 0.1984 & 597 & 23250 & Double \\
               & $4096$ & 1 & $40$ & $576$& 4 & $6.94 \times 10^{-47}$ & 0.2500 & 947 & 23250 & Double \\
            \hline
    \end{tabular}
    \caption{Parameters of the simulations. Three sets were performed using: hyperviscosity exponent $n=2$ (Section \ref{sec:drag_nn2}); decimated simulations (fractal dimension $D<2$) with $n=2$ (Section \ref{sec:fractal}); and $n=8$ (Appendix \ref{app:nn8_results}). $N$ spatial resolution, $N_{\text{ens}}$ number of ensemble members, $\epsilon_{\text{in}}$ average energy injection rate, $k_f$ forcing wavenumber, $\Delta k$ half the forcing range width, $\nu_n$ hyperviscosity coefficient, $\mu$ friction coefficient, large-scale Reynolds number $Re_{\mu}$,  Reynolds number $Re$ (Eq. \ref{eq:reynolds_numbers}), and the floating-point precision utilised.}
        \label{tab:simulation_params}
    \end{center}
\end{table}

Equation \eqref{eq:vorticity} was solved using a standard pseudospectral method with  $2/3$ dealiasing. Time integration was performed using a second-order Runge--Kutta method, with an implicit step for the dissipation terms. The pseudospectral code is based on a parallel CPU Fortran code developed by the team of Prof. Pablo Mininni (Universidad de Buenos Aires) \citep{mininni2011}. Our implementation is written in Python and uses CuPy (version 13.4) to run entirely on a GPU \citep{okuta2017}, and is publicly available \citep{Benavides2026code}. It has the added capability of running multiple ensemble members, $N_{\text{ens}}$. Given the wide availability of NVIDIA L40S GPUs in our local computing facility, all $n=2$ runs employed single-precision floating-point operations (Table \ref{tab:simulation_params}). L40S GPUs are optimised for single-precision arithmetic, and this further allowed for a larger number of ensemble members to fit within a single GPU. We have checked our results against a few double-precision test runs, giving statistically identical results, in line with recent results in other turbulent contexts \citep{Karp2026}. To compute reliable turbulence statistics, simulations were performed across multiple independent ensemble members where possible. Time-averaging was performed over statistically stationary states across these ensembles.

Two of the primary observables in this study are the energy spectrum and the energy (and enstrophy) flux. Under the assumption of statistical isotropy, Fourier modes are grouped into discrete wavenumber shells of radius $|\bm{k}|=k$ and unit width. The one-dimensional kinetic energy spectrum $E(k,t)$ is defined by summing modal contributions within each shell:
\begin{equation}
    E(k, t) = \frac{1}{2} \sum_{k\leq |\bm{k}|<k+ 1} |\hat{\bm{u}}|^2(\bm{k},t) = \frac{1}{2} \sum_{k\leq |\bm{k}|<k+ 1} \hat{\psi}^*(\bm{k},t)\hat{\omega}(\bm{k}, t),
    \label{eq:energy_spectrum}
\end{equation}
where $\hat{g}$ and $\hat{g}^*$ represent the Fourier transform of a field $g$ and its complex conjugate, respectively. The energy spectrum was averaged over ensemble members and over time, which we call $E(k)$. KLB theory predicts $E(k)\propto k^{-5/3}$, and a steepening produces a more negative exponent. The other prediction from KLB is the presence of a constant, shell-integrated energy flux,
\begin{equation}
    \Pi_{E}(k,t) = \frac{1}{2}\sum_{|\bm{k}|<k} \hat{\psi}^*(\bm{k},t)\widehat{\bm{u}\cdot \nabla\omega}(\bm{k},t),
    \label{eq:flux_E}
\end{equation}
in the inverse energy cascade inertial range $(k_\mu<|\bm{k}|<k_f)$. The energy flux measures the net energy transfer due to the nonlinear term in Eq. \eqref{eq:vorticity} from modes within $|\bm{k}|<k$ into modes $|\bm{k}|>k$. A negative energy flux implies energy from larger modes (smaller scales) being transferred to smaller modes (larger scales), hence an inverse cascade of energy. Following the energy spectrum, we denote its ensemble- and time-average by simply removing its time dependence. This constant average flux should be equal to minus the energy injection rate by the forcing, $\Pi_E(k) \approx -\epsilon_{\text{in}}$, in ideal conditions of $Re_\mu \rightarrow \infty$. 
Similarly, a constant enstrophy flux,
\begin{equation}
    \Pi_{\Omega}(k,t) = \frac{1}{2}\sum_{|\bm{k}|<k} \hat{\omega}^*(\bm{k},t)\widehat{\bm{u}\cdot \nabla\omega}(\bm{k},t),
    \label{eq:flux_Omega}
\end{equation}
is predicted in the forward enstrophy cascade inertial range $(k_f<|\bm{k}|<k_\nu)$, with an average of $\Pi_\Omega(k)\approx k_f^2\epsilon_{\text{in}}$. Flux of energy is zero in the enstrophy cascade range, as is the flux of enstrophy in the energy cascade range.

\subsection{Results}
\begin{figure}
  \centering
  \includegraphics[width=\textwidth]{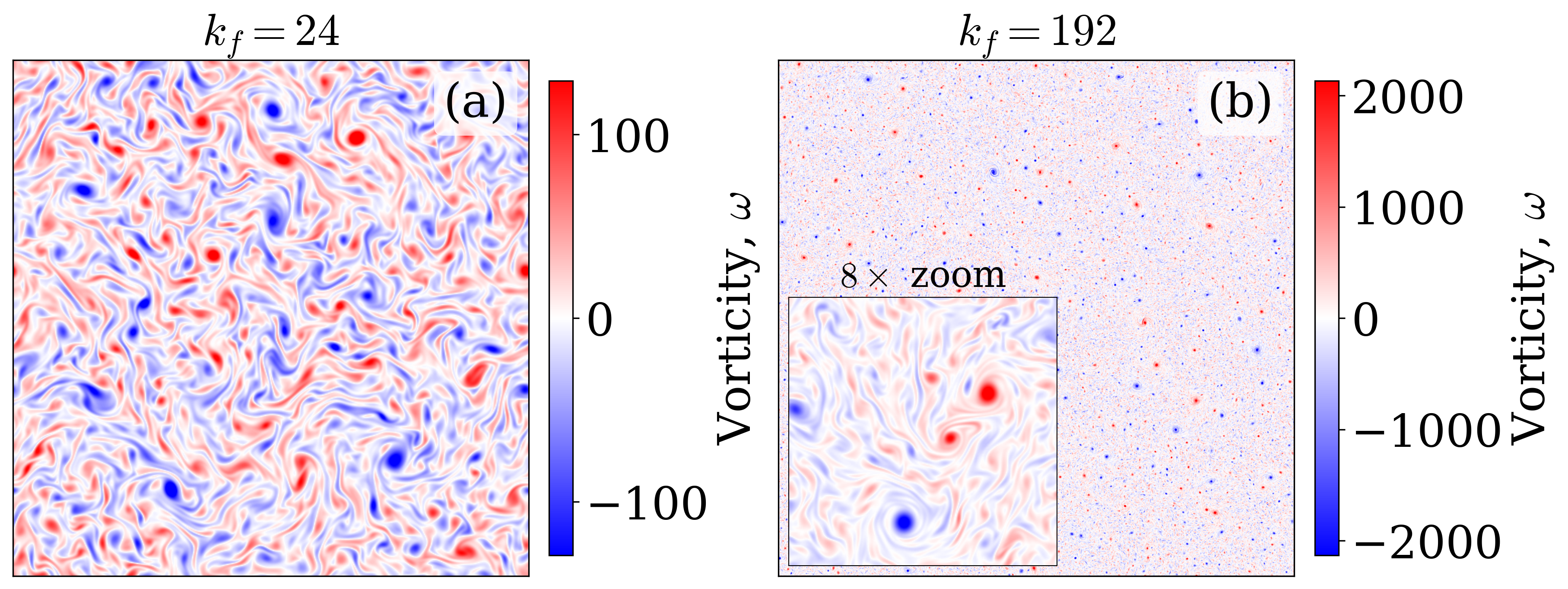}
    \caption{Vorticity, $\omega$, snapshots for two-dimensional turbulent flow with linear friction and $n=2$ hyperviscosity. Vorticity snapshots produced at the end of the simulation with (a) $k_f = 24$ ($N=512$ resolution), and (b) $k_f = 192$ ($N=4096$ resolution). The latter shows strongly coherent and energetic vortices. Inset: a zoomed snapshot of the vorticity from the bottom left corner.}
    \label{fig:vorticity_unconstrained}
\end{figure}
\begin{figure}
  \centering
  \includegraphics[width=\textwidth]{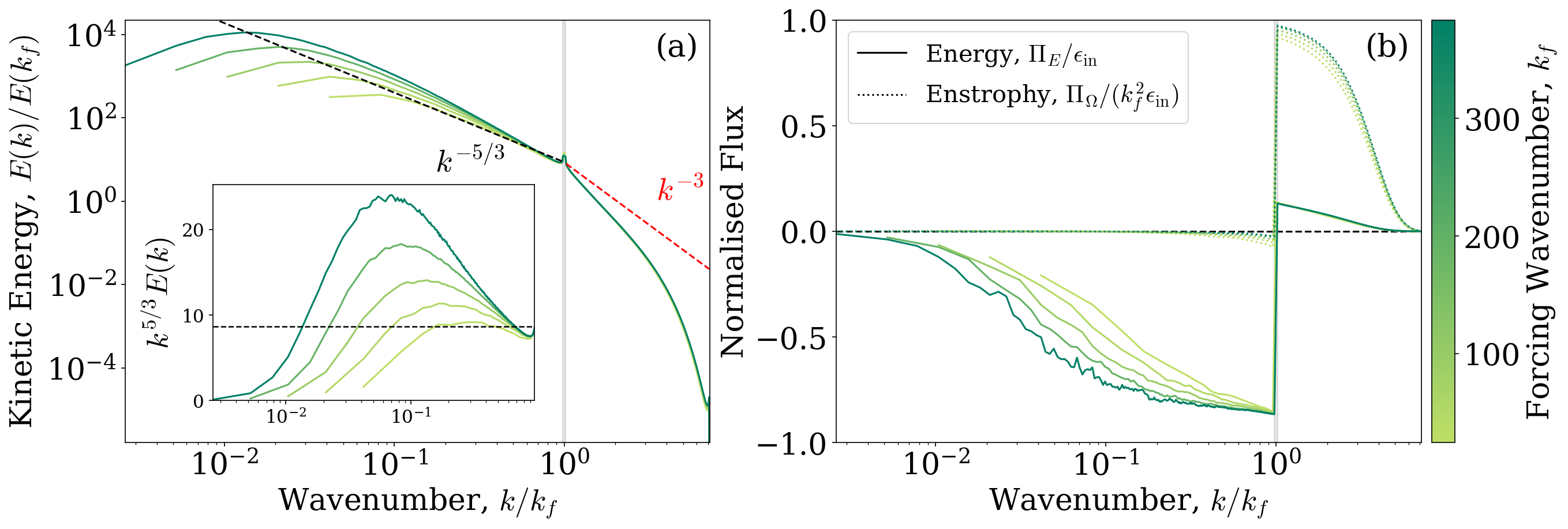}
    \caption{Energy spectra and fluxes for two-dimensional turbulence with linear friction and $n=2$ hyperviscosity across forcing wavenumbers $24\leq k_f\leq 384$, corresponding to resolutions $512 \leq N \leq 8192$. Averaged in time and over ensemble members. (a) Energy spectra, normalised using the forcing scale, $k_f$, as a reference. Dotted lines indicate the classical KLB predictions of $k^{-5/3}$ (inverse cascade, black) and $k^{-3}$ (direct cascade, red). Inset shows the compensated spectra. (b) Energy flux $\Pi_E$ (solid line) and enstrophy flux $\Pi_{\Omega}$ (dotted line), normalised by their respective injection rates $\epsilon_{\text{in}}$ and $k_f^2 \epsilon_{\text{in}}$.}
    \label{fig:nn2_results}
\end{figure}

The lowest-resolution run, with $k_f = 24$ and $N = 512$, shows no clear signs of either strongly coherent and energetic vortices (Fig. \ref{fig:vorticity_unconstrained}(a)) or spectral steepening (Fig. \ref{fig:nn2_results}(a)). For this run, the friction acts strongly in the supposed inertial range, something clearly seen in Fig. \ref{fig:nn2_results}(b), where the energy flux decays sharply away from the forcing scale. Furthermore, the friction also seems to act on the forcing scale, evident from the reduction of forward enstrophy flux compared with runs with larger $k_f$ and relatively weaker friction (larger $Re_\mu$). Therefore, although this run might contain something close to a $-5/3$ power law exponent for the energy spectrum, the conditions from KLB theory of a constant energy flux are not satisfied and the friction is affecting the forcing scale. With subsequent increases of $k_f$ (equivalently, increasing $Re_\mu$ or the domain size), the friction begins to weaken near the forcing scale and the energy spectrum begins to steepen beyond the $-5/3$ exponent. The larger $k_f$, the stronger the deviation from $-5/3$ (with no sign of saturation in the steepening; Fig. \ref{fig:nn2_results}(a) and inset) and the closer the energy flux becomes to being constant in the inertial range (Fig. \ref{fig:nn2_results}(b)).  
The highest-resolution run, with $k_f = 384$ and $N = 8192$, is the closest to having a constant energy flux near the forcing scale, yet shows the strongest deviation from $-5/3$. It is dominated by a `gas' of strongly coherent and energetic vortices. Fig. \ref{fig:vorticity_unconstrained}(b) shows a snapshot of the $k_f = 192$ run, exhibiting a similar vortex gas (the $k_f = 384$ run is hard to visualise due to the small size of the vortices relative to the domain size). Notice the colour bar in Fig. \ref{fig:vorticity_unconstrained}(b), which is about 10 times larger than that of the $k_f= 24$ run in Fig. \ref{fig:vorticity_unconstrained}(a). The results of Appendix \ref{app:nn8_results} are similar, but with a final run forcing at $k_f = 576$ that shows a more constant energy flux in the inverse energy cascade inertial range, and no evidence of a saturation in the steepening of the energy spectrum (Fig. \ref{fig:nn8_results}).

These simulations confirm and extend the work of previous studies, showing clear evidence that a steepening of the energy spectrum does indeed occur upon adequately separating the forcing and dissipation scales. Importantly, this is the case even without the implementation of a hypo-friction, ruling out a hypo-friction-induced bottleneck as the cause. The steepening is, as others have noted, accompanied by the formation of strongly coherent and energetic vortices. In the next section, we present the first dynamical evidence, via `intervention experiments', that these vortices are indeed responsible for the steepening of the energy spectrum.

\section{Fractal Fourier decimation in 2D turbulence \label{sec:fractal}}
\subsection{Numerical implementation \label{subsec:numerical_fractal}}
To isolate the role of coherent structures in driving spectral deviations, we employ fractal Fourier decimation, a Fourier-space filtering technique that reduces the effective spatial dimension, $D$, of the flow. It does so by keeping a randomly chosen set of Fourier modes such that the number of modes in a ball of radius $k$ is proportional to $k^D$ for large $k$. The particular implementation is based on \cite{frisch2012}, where a Fourier decimation operator $\zeta_D$ is defined such that, if $\bm{u}(\bm{x},t) = \sum_{\bm{k}} e^{i \bm{k} \cdot \bm{x}} \hat{\bm{u}}(\bm{k},t)$, then
\begin{equation}
    (\zeta_D \bm{u})(\bm{x},t) = \sum_{\bm{k}} e^{i \bm{k} \cdot \bm{x}} \theta_{\bm{k}} \hat{\bm{u}}(\bm{k},t).
\end{equation}
The mask values $\theta_{\bm{k}}$ are independent random variables chosen to be
\begin{equation}
\theta_{\bm{k}} = 
    \begin{cases} 
        1 & \text{with probability } h_k, \\ 
        0 & \text{with probability } 1 - h_k. 
    \end{cases}
\end{equation}
To ensure that the decimated field remains real, we set $\theta_{-\bm k}=\theta_{\bm{k}}$. The mask is assigned at the initial time and stays fixed during the remaining time of the run.
The $D$-dimensional dynamics are then achieved by choosing
\begin{equation}
    h_k = C(k/k_0)^{D-2}, \quad 0 < D \leq 2, \quad 0 < C \leq 1,
\end{equation}
where $k_0$ is a reference wavenumber; we choose $C = k_0 = 1$. \cite{kankaria2026} have also considered a homogeneous decimation in Fourier space, $h_k = \text{const.}$, but have found no significant qualitative difference in using this approach. 
The Fourier decimation operator is applied to the 2D Navier--Stokes equation and Eq. \eqref{eq:vorticity} becomes
\begin{equation}
\partial_t \omega + \zeta_D\left[\bm{u} \cdot \nabla \omega\right] = (-1)^{n+1}\nu_n \nabla^{2n} \omega - \mu \omega + f. \label{eq:fractal_2D}
\end{equation}
Note that, since $\zeta_D$ commutes with linear differential operators, explicit projection is only required on the non-linear term as long as the operator is applied to the initial condition. Eq. \eqref{eq:fractal_2D} has the same conserved quantities as its fully 2D counterpart, Eq. \eqref{eq:vorticity} \citep{frisch2012}.

There is evidence from past work on fractally decimated 3D turbulence and the stochastically forced Burgers equation in 1D indicating that performing fractal decimation removes coherent structures from the flow. The work of \cite{lanotte2015} showed that intermittency, commonly associated with coherent vortex filaments, disappears below $D=2.98$. Indeed, recent work by \cite{kankaria2026} has shown this loss of coherent vortex filaments more explicitly. Similar results are found for the stochastically forced one-dimensional Burgers equation, which loses its shocks upon fractal decimation \citep{Buzzicotti2016a,Buzzicotti2016b}. It is for this reason that we chose fractal decimation to achieve 2D turbulence without vortices. Interestingly, the first study on fractal Fourier decimation in turbulent flows was done in two dimensions, yet it did not report any loss of strongly coherent vortices \citep{frisch2012}. This is in fact because they forced within the dissipation range, resulting in a suppression of coherent vortex formation. As we will see below, this is a crucial detail which we correct, thereby changing the results significantly.

To evaluate how fractal decimation influences vortex formation and the resulting turbulence statistics, we applied it to the higher-resolution runs from Section \ref{sec:drag_nn2} with varying values of $D$ between $1.98 \leq D < 2.00$ (Table \ref{tab:simulation_params}). The case of $D=2.00$ is simply the run described in Section \ref{sec:drag_nn2}. When $D$ approaches $D = 2.00$,
the number of modes removed within the energy cascade inertial range may become low, introducing finite-size effects and poor statistical sampling. To minimise these effects we ran multiple ensemble members, with each ensemble member having a different randomly generated mask $\theta_{\bm{k}}$. We chose $N_{\text{ens}} = 10$, except for a few cases with resolution $N=8192$ near $D=1.98$ due to memory limitations in the GPUs used. Performing these tests at larger $k_f$ (and therefore larger resolution $N$) also increased the number of `off' modes within the inertial range, improving statistical sampling. 

\subsection{Effect of fractal decimation on vortices and KLB predictions}
\begin{figure}
  \centering
  \includegraphics[width=\textwidth]{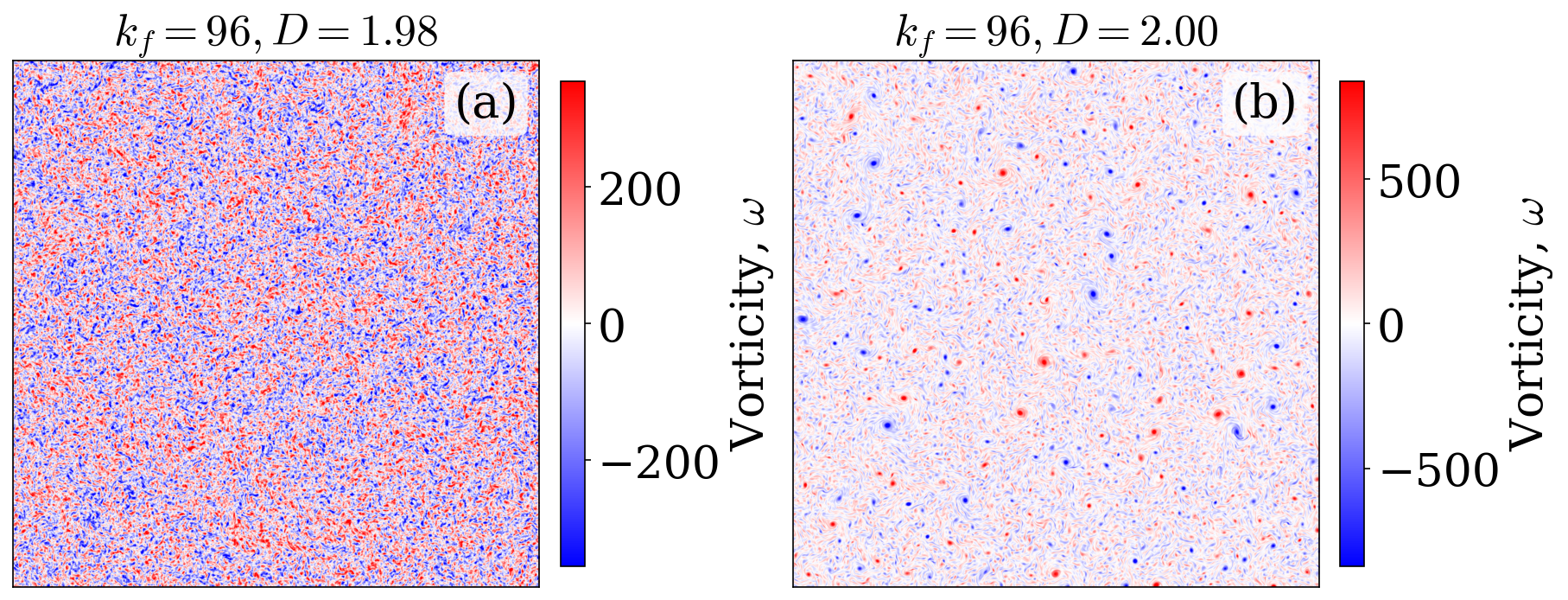}
    \caption{Comparison of vorticity, $\omega$, snapshots for decimated and regular two-dimensional turbulence with linear friction, $n=2$ hyperviscosity, and forcing wavenumber $k_f=96$ (resolution $N=2048$). (a) Decimated vorticity snapshot produced at the end of the simulation where $D=1.98$ with max vorticity $\omega_{\text{max}} \approx 350$. (b) vorticity snapshot produced at the end of the standard simulation ($D=2.00$) with max vorticity $\omega_{\text{max}} \approx 800$.} 
    \label{fig:vorticity_decimated}
\end{figure}

We first demonstrate the effect of fractal Fourier decimation by comparing $D=1.98$ with $D=2.00$. Figure \ref{fig:vorticity_decimated} shows a snapshot of vorticity for the $k_f = 96$ $(N=2048)$ run at $D = 1.98$ (Fig. \ref{fig:vorticity_decimated}(a)) and at $D=2.00$ (Fig. \ref{fig:vorticity_decimated}(b)). 
While the $D=2.00$ run shows clear signs of the `vortex gas' discussed in Section \ref{sec:drag_nn2}, the coherent vortices are missing in the case of $D=1.98$, where the vorticity distribution appears more uniform, containing no regions of strong vorticity (notice the colour bar scales). Through fractal Fourier decimation we have therefore achieved our goal of removing coherent vortices from 2D turbulence by modifying the dynamical equations instead of relying on a time-dependent filtering approach. It remains to be seen that what we end up with resembles 2D turbulence and whether it follows the KLB predictions, as is expected.

\begin{figure}
  \centering
  \includegraphics[width=\textwidth]{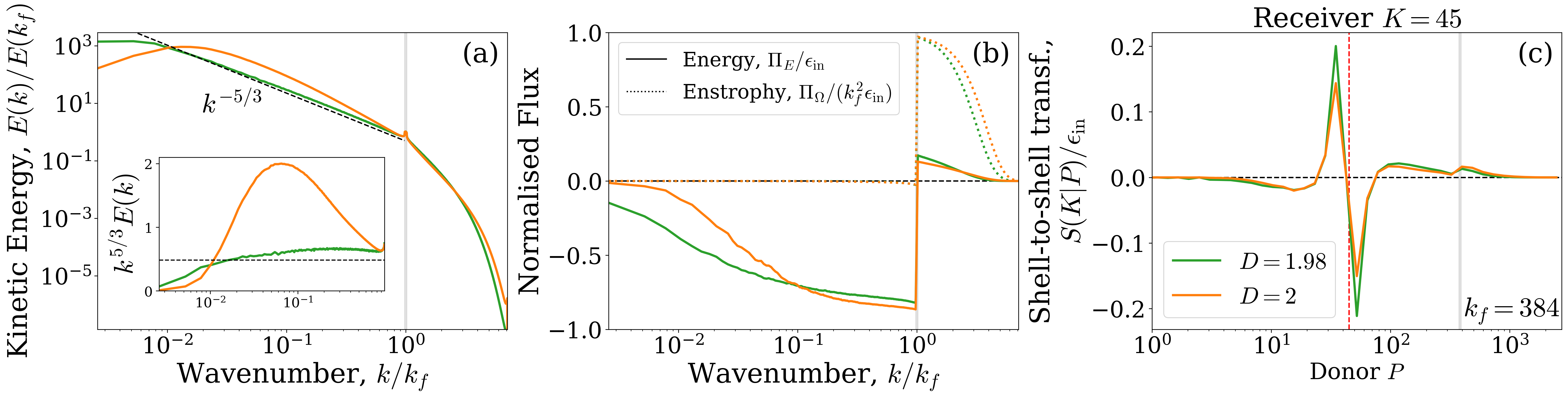}
    \caption{Comparison of statistics for decimated ($D=1.98$, green lines) and regular ($D=2.00$, orange lines) two-dimensional turbulence with linear friction, $n=2$ hyperviscosity, and forcing wavenumber $k_f=384$ (resolution $N=8192$). Averaged in time and over ensemble members. (a) Energy spectra, normalised using the forcing scale, $k_f$, as a reference. Dotted line indicates the classical KLB prediction of $k^{-5/3}$ (inverse cascade, black). Inset: compensated spectrum in the inverse energy cascade inertial range. (b) Energy flux $\Pi_E$ (solid line) and enstrophy flux $\Pi_{\Omega}$ (dotted line), normalised by their respective injection rates $\epsilon_{\text{in}}$ and $k_f^2 \epsilon_{\text{in}}$. (c) Shell-to-shell transfer $S(K|P)$, normalised by the energy injection rate, into shell $K=45$ from donor shells $P$. Grey vertical bar represents the forcing range.}
    \label{fig:decimated_results}
\end{figure}

To do so, we look at the time- and ensemble-averaged energy spectra and flux for the $k_f = 384$ $(N=8192)$ run (Fig. \ref{fig:decimated_results}(a),(b)). 
The energy spectrum for the $D=1.98$ run no longer has the steepening (Fig. \ref{fig:decimated_results}(a) and inset), and its energy spectrum follows much more closely the $-5/3$ prediction. The spectral slope falls off slightly along the inertial range, but this is due to the presence of the friction still acting at those scales. This sharp contrast in spectral exponents under fractal decimation was not found in \cite{frisch2012} for the reasons mentioned above: they forced at small scales in the dissipation range and therefore did not create strongly coherent and energetic vortices. The energy and enstrophy flux look slightly different, with a sharper fall-off in flux towards large scales in the $D=2.00$ case, although this is likely due to the change in energy spectra (Fig. \ref{fig:decimated_results}(b)). While the $D=1.98$ run does seem to have a more `ideal' (constant) energy flux than the $D=2.00$ case, the presence of the friction still makes it non-uniform.

Fractal decimation provides us with the opportunity to investigate the effect of strongly coherent and energetic vortices on energy transfers. In particular, we can now test whether the locality of energy transfers changes between the vortex-dominated ($D=2.00$) and decimated ($D=1.98$) runs, as was suspected in previous studies. To do so, we measured the shell-to-shell transfer \citep{MaltrudValli1993}, 
\begin{equation}
    S(K|P) := - \int\bm{u}^K \cdot (\bm{u}\cdot\nabla )\bm{u}^P d^2x,
\end{equation}
where $\bm{u}^K(\bm{x},t)$ is the isotropic band-pass filtered velocity field within a shell $K<|\bm{k}|<K+1$. This quantity measures the energy transferred into the shell $K$ (`receiver') from the shell $P$ (`donor'), so that $S(K|P)>0$ means energy flows from a shell $P$ into the shell $K$. Fig. \ref{fig:decimated_results}(c) shows the shell-to-shell transfer into the shell $K=45$ for both runs, normalised by the energy injection rate $\epsilon_{\text{in}}$. Modulo changes likely resulting from a different energy spectrum, the shell-to-shell transfer looks practically identical for both runs. Both exhibit forward transfers associated with non-local triads \citep{MaltrudValli1993}, which should become negligible when summing over nearby shells \citep{Aluie2009}, as well as inverse transfers that are weakly non-local. There is a small signature of non-local energy transfers from the forcing scale (grey vertical bar in Fig. \ref{fig:decimated_results}(c)), but this is present in both runs. The behaviour for other values of $K$ within the inertial range is qualitatively similar. This seems to suggest that, unlike in the case of the 2D condensate, the vortices are not significantly affecting the locality of energy transfers within the inertial range. The question of how vortices interact with the turbulent `background' remains unclear from our results.

A downside to comparing with the runs from Section \ref{sec:drag_nn2} is that the friction acts on most of the would-be inertial range, preventing us from reproducing idealised KLB conditions. As a further test on whether decimated 2D turbulence truly reproduces the predictions from KLB theory, and indeed whether KLB predictions are realisable at all, we performed a more idealised simulation aimed at maximising the extent of the inertial range. For this run, we chose $N=1024, N_{\text{ens}} = 10, \epsilon_{\text{in}} = 10, k_f = 144, \Delta k=1, n=8, \nu_8 = 7.45\times10^{-38}$, run using double-precision arithmetic. Instead of a linear friction term $-\mu \omega$, we introduced localised large-scale dissipation via the so-called hypo-friction, $(-1)^{m+1}\mu_m\nabla^{-2m}\omega$ (for $m=0$ we recover the linear friction). We chose $m=2$ and $\mu_2 = 1.26$, so that the inertial range does not feel the large-scale dissipation. 
\begin{figure}
  \centering
  \includegraphics[width=\textwidth]{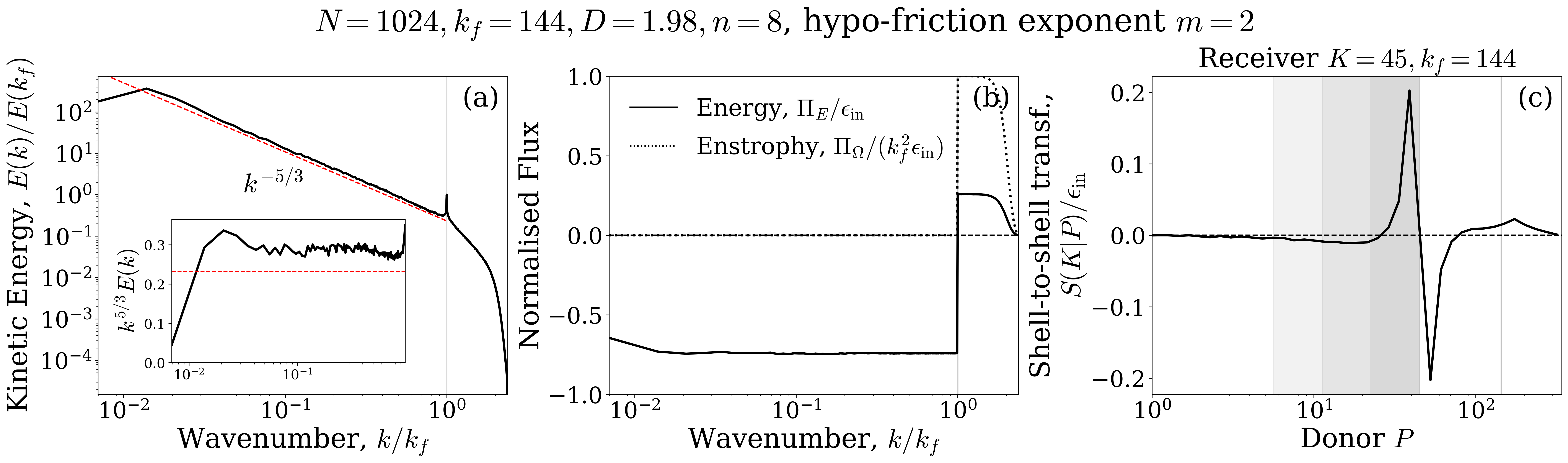}
    \caption{Simulations of decimated two-dimensional turbulence at $D = 1.98$, resolution $N=1024$, hyperviscosity with exponent $n=8$, forcing at $k_f = 144$, and hypo-friction with exponent $m=2$. Averaged in time and over 10 ensemble members. (a) Energy spectra, normalised using the forcing scale, $k_f$, as a reference. Dotted line indicates the classical KLB prediction of $k^{-5/3}$ (inverse cascade, black). (b) Energy flux $\Pi_E$ (solid line) and enstrophy flux $\Pi_{\Omega}$ (dotted line), normalised by their respective injection rates $\epsilon_{\text{in}}$ and $k_f^2 \epsilon_{\text{in}}$. (c) Shell-to-shell transfer $S(K|P)$, normalised by the energy injection rate, into shell $K=45$ from donor shells $P$. We emphasise the degree of locality using the grey shaded regions which represent, in order of darkest to lightest, $K/P$ less than 2, 4 and 8.}
    \label{fig:hypo_example}
\end{figure}
The time- and ensemble-averaged spectra, flux, and shell-to-shell transfer are shown in  Fig. \ref{fig:hypo_example}. Panels (a) and (b) are in clear agreement with KLB theory, showing a $-5/3$ spectral exponent over at least one order of magnitude in wavenumber $k$ (Fig. \ref{fig:hypo_example}(a)), associated with a constant inverse energy flux (Fig. \ref{fig:hypo_example}(b)). The shell-to-shell transfer shows weak non-locality, with most of the inverse transfer going to shells $K$ coming from donors $P$ that are between 2 and 4 times smaller than $K$ (Fig. \ref{fig:hypo_example}(c) and grey shaded regions). 

\subsection{Effective dimension and disappearance of vortices}
So far, we have shown that fractal decimation prevents the formation of vortices, and that the resulting system produces statistics which are in agreement with the predictions of KLB theory. Our chosen comparison was done at $D=1.98$, meaning that strongly coherent and energetic vortices disappear between $D=1.98$ and $D=2.00$. In this section, we investigate how and at what effective dimension $D$ the vortices stop forming. To do so, we have performed a series of simulations spanning $1.98\leq D \leq 2.00$ at increasing resolutions, as described in Section \ref{subsec:numerical_fractal} and Table \ref{tab:simulation_params}. To quantify the presence of strongly coherent and energetic vortices we measured the vorticity kurtosis $\mathcal{K}$,
\begin{equation}
    \mathcal{K} = \frac{\langle \omega^4 \rangle}{\langle \omega^2 \rangle^2},
\end{equation}
following previous work on coherent vortices \citep{mcwilliams1984,MaltrudVallis1991,danilov2001long,Vallgren2011,Burgess2015}. Kurtosis can be interpreted geometrically as the following \citep{mcwilliams1984}: for a field of compact vortices of scale $a$ separated by an average distance of $b$, kurtosis scales as $K \propto (b/a)^2 $. An elevated kurtosis thus reflects an increasingly sparse distribution of intense coherent structures. For a Gaussian random field, representing a spatially homogeneous vorticity distribution without coherent structures, the value is $K = 3$. The kurtosis of the vorticity field was also investigated in 3D fractally decimated turbulence by \cite{lanotte2015}, who noted its approach towards the Gaussian value of $K=3$ for dimensions $D<3$.

\begin{figure}
    \centering
    \includegraphics[width=0.8\linewidth]{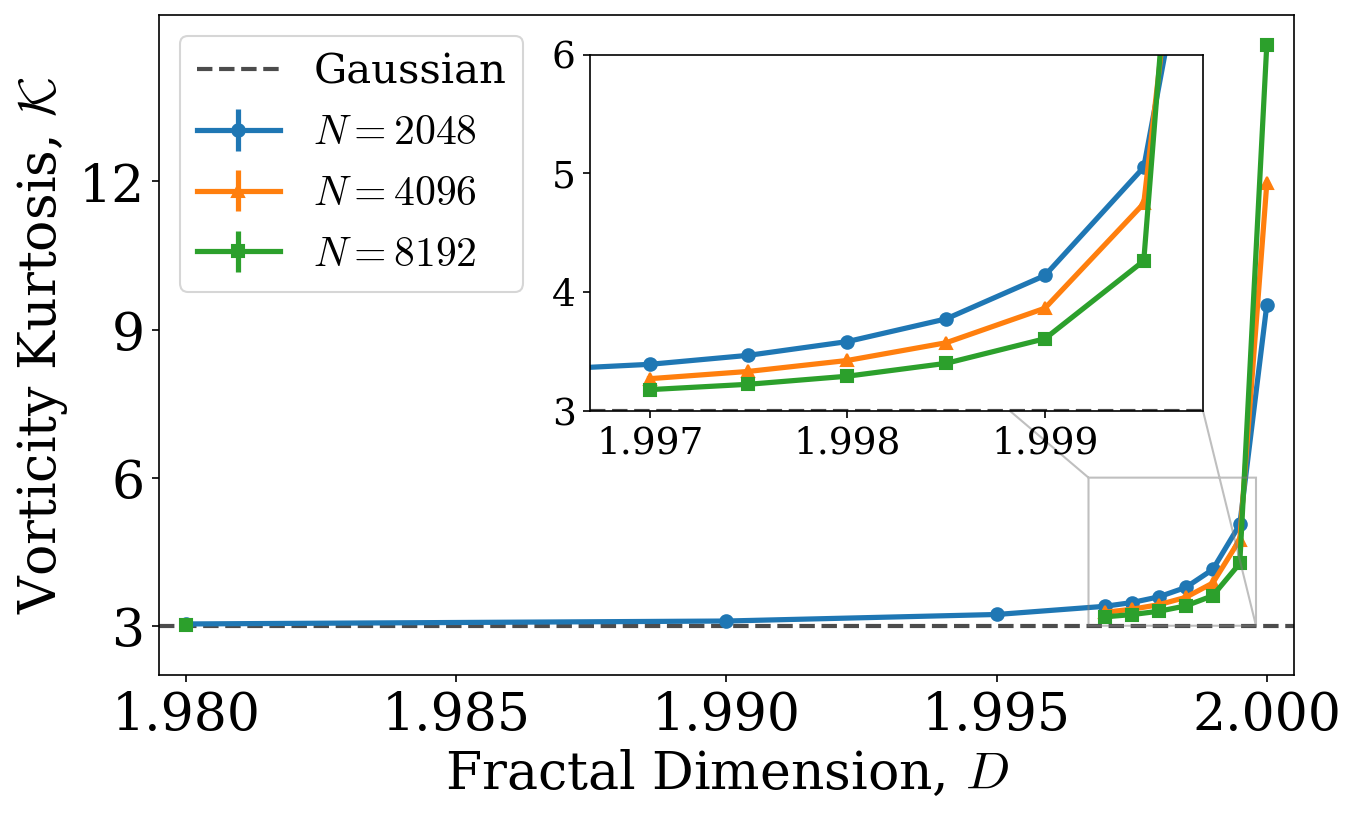}
    \caption{Vorticity kurtosis, $\mathcal{K}$, as a function of the effective dimension $D$, for various resolutions $N$ (Table \ref{tab:simulation_params}). Averaged in time and over ensemble members. Dashed line at $K=3$ represents the kurtosis for a Gaussian field.}
    \label{fig:kurtosis}
\end{figure}
Figure \ref{fig:kurtosis} shows the time- and ensemble-averaged kurtosis for each run, plotted against the system's effective fractal dimension $D$.  In standard runs ($D=2.00$), $K > 3$, reflecting strong spatial intermittency driven by isolated, strongly coherent structures. As the size of the inertial range increases with resolution, we see a larger value of kurtosis, associated with more coherent and energetic vortices. This fact is also reflected in the increasing spectral steepening in Section \ref{sec:drag_nn2} and Fig. \ref{fig:nn2_results}(a). On the other extreme, at $D=1.98$, we see that the kurtosis approaches $K\approx 3$ regardless of the resolution, suggesting that the vorticity field is approximately Gaussian with no coherent structures. This reduction in kurtosis coincides with the recovery of classical KLB scaling, providing further evidence that strong coherent vortices are responsible for the breakdown of classical cascade theory in 2D turbulence. Between $D=1.98$ and $D=2.00$ the vorticity must go from Gaussian to intermittent (with coherent vortices). Looking first at the $N=2048$ runs, we see that kurtosis increases sharply above $D = 1.999$ (Fig. \ref{fig:kurtosis} and inset). That said, this increase appears quite smooth, with $\mathcal{K}$ already increasing slightly at $D = 1.995$. However, as noted in Section \ref{subsec:numerical_fractal}, this smooth increase is due to the fact that, for $D\lessapprox 2.00$ and $N=2048$, only a small number of modes in the inertial range are masked, resulting in a finite-size effect. By increasing the size of the inertial range for a fixed effective fractal dimension $D$, more modes are masked, reducing the finite-size effect. Indeed, in the inset of Fig. \ref{fig:kurtosis} we see evidence of this, where the kurtosis decreases for larger resolution and inertial ranges. The decrease of $\mathcal{K}$ for $D<2$ suggests that, in the `thermodynamic limit', any run with $D<2$ becomes Gaussian. Given that, on the other hand, kurtosis increases with inertial range size at $D=2.00$, this suggests the presence of a phase transition marking the fractal dimension where coherent vortices appear. If a critical fractal dimension $D_c$ for vortex formation exists, it must satisfy $1.9995 <D_c<2.00$ and is likely $D_c=2.00$. Investigating the existence and dynamical origin of this possible phase transition is left for future work. 

\section{Discussion and conclusions \label{sec:discussion_conclusions}}
In this work we have presented clear evidence that Kraichnan--Leith--Batchelor (KLB) similarity theory for two-dimensional (2D) turbulence breaks down, even in the presence of linear friction as a large-scale dissipation mechanism (Section \ref{sec:drag_nn2}). This occurs once the forcing scale is sufficiently separated from both small- and large-scale dissipation ranges, and is manifested most apparently in the steepening of the energy spectrum beyond the $k^{-5/3}$ prediction. Our results show no evidence of this steepening saturating at a particular exponent. As others have pointed out in the past, this steepening coincides with the appearance of strongly coherent and energetic vortices in the flow. However, beyond a filtering decomposition of the vorticity field done \textit{ex post facto}, no direct dynamical evidence for the vortices' role in the breakdown has been presented. Our work is the first to provide such evidence by producing vortex-free 2D turbulence runs whose statistics are in agreement with KLB theory (Section \ref{sec:fractal}). This was achieved by applying fractal Fourier decimation, a technique which reduces the effective spatial dimension $D$ by masking a small fraction of random Fourier modes. We have further presented evidence that, if a critical dimension for vortex formation exists, it lies in $1.9995<D_c<2$.

The comparison between the standard $D=2.00$ and decimated vortex-free runs revealed no significant difference in the locality of the energy transfers, suggesting that the breakdown of KLB theory is not caused by the strongly coherent and energetic vortices producing non-local energy transfers (as occurs in 2D condensates). The dynamical role of vortices, and their interaction with the `incoherent' turbulent background and forcing scale, therefore remains to be seen. 
One possible perspective is that the vortices are, in some sense, separate dynamical entities that are mostly decoupled from the background flow and energy cascade process. This view is implicit in filtering studies which find that the background recovers KLB scaling \citep{borue1994,Burgess2015}, and is in the same spirit as some models for vortex filament evolution in 3D intermittent flows \citep{ShePRL1991,ShePRSA1991}. However, other studies emphasise the active role of vortices in controlling the flow and its energy budget \citep{scott2007,Fontane2013}, and \cite{valadao2026} recently argued that a non-negligible fraction of the energy flux is carried by vortex--background interactions.

The decimated and vortex-free simulations also bring into question the precise physical mechanisms responsible for the inverse cascade. In physical space, these are often attributed to actions done to or by a vortex, such as vortex mergers or clustering \citep{kraichnan1967,McWilliams1990,Nielsen1996} and vortex thinning \citep{Kraichnan1976,Chen2006,xiao2009}. However, the inverse cascade of energy is still present in our runs containing no vortices, making it less clear how these (or versions of these) mechanisms act to form the cascade in such cases. It is of course possible that, given the strong modification that fractal decimation imposes on the advection term in the Navier--Stokes equation, these mechanisms are not present in the decimated runs, yet are indeed the primary drivers of the cascade in real 2D flows. This ties back to the question of what the dynamical role of vortices is in these flows, as discussed in the previous paragraph.

Our work has pointed to new questions regarding the dynamical role of coherent vortices in 2D turbulence, and has demonstrated the utility of fractal Fourier decimation as a tool for studying coherent structure formation, complementing its use in 3D turbulence and the Burgers equation \citep{lanotte2015,Buzzicotti2016a,Buzzicotti2016b,kankaria2026}. Unlike filtering approaches applied to existing flow fields, decimation acts on the dynamics themselves, allowing direct comparison between flows with and without vortices under otherwise identical conditions. Several questions remain open, such as the role of coherent vortices in the turbulent cascade, as well as why such a small reduction in effective dimension, masking only a small fraction of Fourier modes, is sufficient to suppress vortex formation entirely, and whether the apparent transition near $ D_c = 2 $ is a genuine phase transition in the limit of an infinite inertial range. 
More broadly, our results reveal that, more than half a century after the foundational work of Kraichnan, Leith, and Batchelor, much is yet to be learned about even the most idealised forms of 2D turbulence.

\backsection[Acknowledgements]{The authors would like to thank Martin Brolly and Richard K. Scott for helpful discussions during the development of this project and manuscript.}

\backsection[Declaration of interests]{The authors report no conflict of interest.}

\backsection[Data availability statement]{The Figshare repository \citep{Benavides2026Data}, preserved at \url{https://doi.org/10.6084/m9.figshare.35160382}, contains (i) example run directories with the exact version of the code used to run the simulations described in the text; (ii) time-series and snapshot data, as well as some post-processed spectrum and flux data, used to create the figures; (iii) the scripts used to generate the figures in the main text. 

The code used to run the simulations of two-dimensional turbulence described in the main text is v2.0 of \texttt{2DHD\_GPU} \citep{Benavides2026code}. It is preserved at \url{https://doi.org/10.5281/zenodo.20024314}, available via the Creative Commons Attribution 4.0 International (CC-BY) license.}

\backsection[Author ORCIDs]{C. K. McCarthy, \url{https://orcid.org/0009-0004-7237-2943}; S. J. Benavides, \url{https://orcid.org/0000-0002-2281-5695}.}

\begin{appen}
\section{With high-order hyperviscosity ($n=8$) 
\label{app:nn8_results}}
In this appendix we present results from runs with a higher hyperviscous exponent, $n=8$ (Table \ref{tab:simulation_params}). These runs are in the same spirit as those in Section \ref{sec:drag_nn2}, which investigate the steepening of the energy spectrum in the inverse cascade inertial range for standard 2D turbulence. The larger hyperviscous exponent produces a dissipation range at small scales which extends far less into larger scales than that with $n=2$. This then means that one can force at smaller scales while still satisfying the condition that the forcing scale is not affected by small-scale dissipation, allowing for the formation of strongly coherent and energetic vortices. For these sets of runs, we forced from $k_f = 72$ (at $N=512$) to $k_f = 576$ (at $N=4096$), the latter resolution being limited by the use of double-precision arithmetic. This was due to very small values of the hyperviscosity coefficient $\nu_8$, itself a result of the large exponent on the Laplacian (Table \ref{tab:simulation_params}). Nevertheless, from these runs we achieved an inertial range that is roughly 50\% larger than the best we could do in the $n=2$ runs from Section \ref{sec:drag_nn2}, providing us with a closer approach to ideal KLB conditions near the forcing scale as well as a further test on potential steepening saturation.

\begin{figure}
    \centering
    \includegraphics[width=\linewidth]{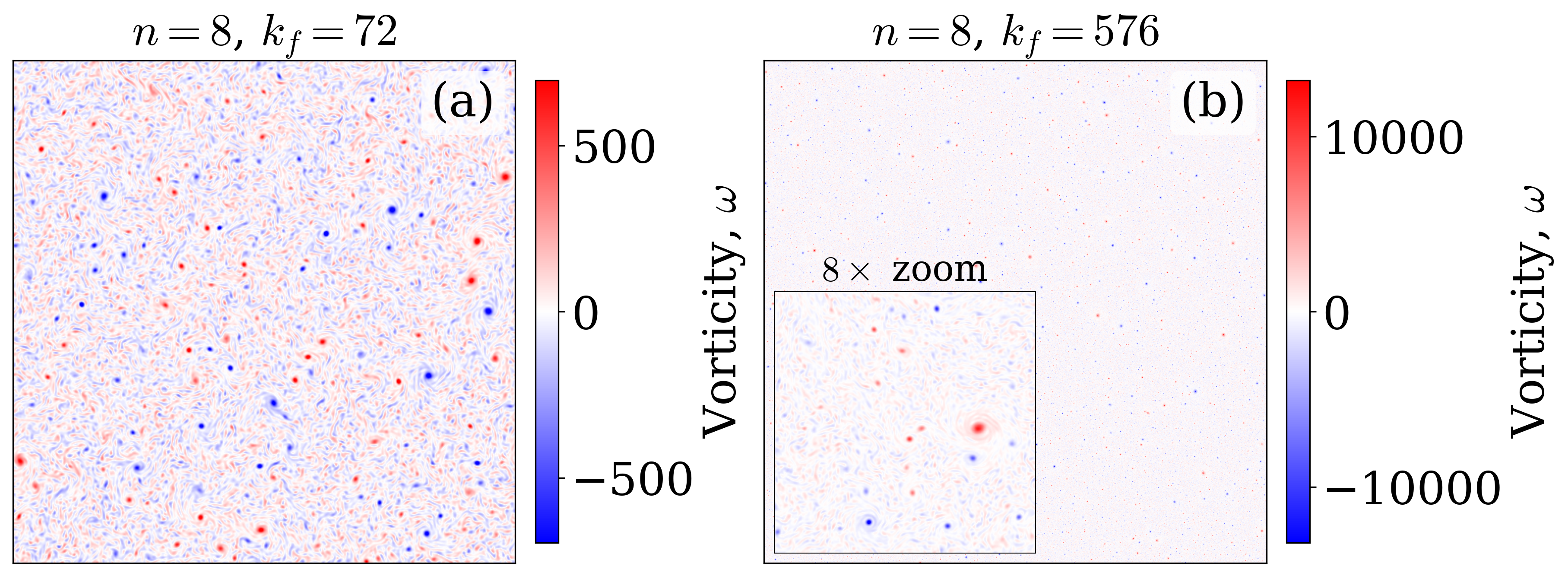}
    \caption{Vorticity, $\omega$, snapshots for two-dimensional turbulent flow with linear friction and $n=8$ hyperviscosity. Vorticity snapshots produced at the end of the simulation with (a) $k_f = 72$ ($N=512$ resolution), and (b) $k_f = 576$ ($N=4096$ resolution). The latter shows more coherent and energetic vortices than the former. Inset: a zoomed snapshot of the vorticity from the bottom left corner.}
    \label{fig:vorticity_nn8}
\end{figure}
In Fig. \ref{fig:vorticity_nn8} we see two snapshots of vorticity from the two extreme cases, $k_f = 512$ (panel (a)) and $k_f = 576$ (panel (b)). Both already contain clear coherent vortices, but the contrast between the vortices and the background vorticity field is much larger in the $k_f = 576$ run (notice the colour bar scales in Fig. \ref{fig:vorticity_nn8}(b)), implying a larger kurtosis value and hinting at stronger steepening.

\begin{figure}
  \centering
  \includegraphics[width=\textwidth]{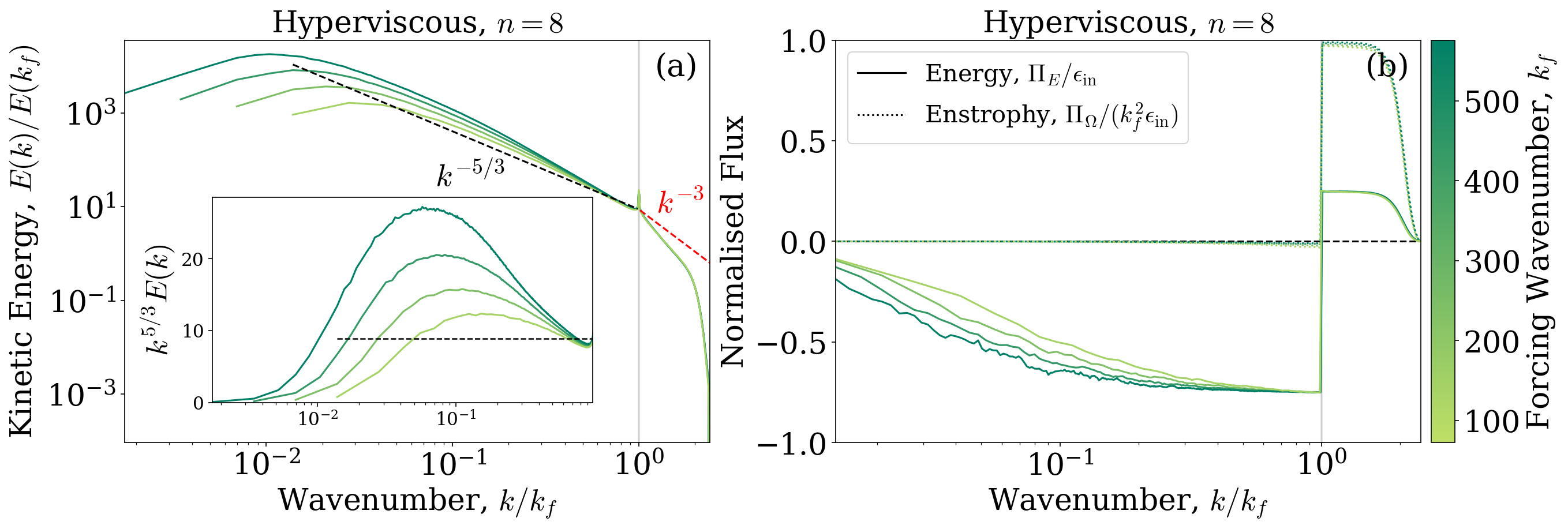}
    \caption{Energy spectra and fluxes for two-dimensional turbulence with linear friction and $n=8$ hyperviscosity across forcing wavenumbers $72\leq k_f\leq 576$, corresponding to resolutions $512 \leq N \leq 4096$. Averaged in time and over ensemble members. (a) Energy spectra, normalised using the forcing scale, $k_f$, as a reference. Dotted lines indicate the classical KLB predictions of $k^{-5/3}$ (inverse cascade, black) and $k^{-3}$ (direct cascade, red). Inset shows the compensated spectra. (b) Energy flux $\Pi_E$ (solid line) and enstrophy flux $\Pi_{\Omega}$ (dotted line), normalised by their respective injection rates $\epsilon_{\text{in}}$ and $k_f^2 \epsilon_{\text{in}}$.}
  \label{fig:nn8_results}
\end{figure}
The energy spectra and flux for these runs are seen in Fig. \ref{fig:nn8_results}. Like the $n=2$ case, the energy spectra from the $n=8$ runs show clear steepening beyond the KLB $-5/3$ prediction (Fig. \ref{fig:nn8_results}(a)). Despite achieving a larger inertial range than in the $n=2$ runs, the steepening does not seem to have saturated, although it could be argued that, near the forcing range, there are hints at a possible saturation. Further tests are required to determine whether the steepening saturates, and its possible exponent. 
The energy flux near the forcing range is now flatter due to the increase in size of the inertial range (Fig. \ref{fig:nn8_results}(b)), providing the closest approach to idealised KLB conditions in this study. Despite this, the steepening is clearly present. Notice the scales smaller than the forcing in both energy and enstrophy fluxes: there is an appreciable range where these fluxes are constant, showing evidence that we are indeed forcing far away from the dissipation scales.

\end{appen}\clearpage

\bibliographystyle{jfm}
\bibliography{main}

\end{document}